\documentclass[12pt,a4paper]{article}

\usepackage[utf8]{inputenc}
\usepackage[T1]{fontenc}
\usepackage[english]{babel}
\usepackage{amsmath,amssymb,amsthm,mathtools}
\usepackage{geometry}
\usepackage{enumitem}
\usepackage[hidelinks]{hyperref}
\newtheorem{theorem}{Theorem}[section]
\newtheorem{proposition}[theorem]{Proposition}
\newtheorem{lemma}[theorem]{Lemma}
\newtheorem{corollary}[theorem]{Corollary}
\theoremstyle{remark}
\newtheorem{remark}[theorem]{Remark}
\theoremstyle{plain}
\newtheorem{mainthm}{Theorem}

\newcommand{\Z}{\mathbb Z}
\newcommand{\bz}{\mathbf 0}
\newcommand{\bq}{\mathbf q}
\newcommand{\bp}{\mathbf +}
\newcommand{\bm}{\mathbf -}
\newcommand{\Ginv}{\mathcal G_{\mathrm{inv}}}

\title{Low-Temperature Gibbs States on the $DF$ Line\\
of the Blume--Emery--Griffiths Model}
\author{Paulo C. Lima\\
Departamento de Matem\'atica, ICEx, UFMG\\
\texttt{lima@mat.ufmg.br}}
\date{}

\begin{document}

\maketitle

\begin{abstract}
We study the Blume--Emery--Griffiths (BEG) model on $\Z^d$, $d\ge2$, on the
line $DF$ of its zero-temperature phase diagram that separates the disordered
and the ferromagnetic regions. Parametrized by $y>-1$, the bond energy on this
line can be written as
$E_y(s,t)=\tfrac12(s-t)^2+\tfrac y2(s^2-t^2)^2$. The three constant
configurations $\bz,\bp,\bm$ are the periodic ground states; $y=0$ is the
Blume--Capel model at the triple point of its ground-state phase diagram and
$y=3$ is the ferromagnetic three-state Potts model. We first prove an
inequality valid at every temperature: for every finite set $D$, the partition
function in $D$ with boundary condition $\bz$ is at least the one with
boundary condition $\bp$ (or $\bm$) when $y\le3$, and at most when $y\ge3$.
Together with exact energies of finite defects and the Peierls condition in
the contour representation of Lebowitz and Mazel, this identifies the stable
ground states at low temperature. For $-1<y<3$ only $\bz$ is stable and the
Gibbs measure is unique among all DLR measures; for $y>3$ only $\bp$ and $\bm$
are stable and every translation-invariant Gibbs measure is a convex
combination of the two ferromagnetic phases; at $y=3$ the three Potts phases
coexist, and in $d=2$ they exhaust all Gibbs measures above the critical
inverse temperature. The selection is entropic for $y<3$ and energetic for
$y>3$. We also compute the leading terms of the truncated free energies of
Fern\'andez, which select the same phases. All temperature thresholds are
pointwise in $y$.
\end{abstract}



% ============================================================
\section{Introduction}
\label{sec:intro}
% ============================================================

The Blume--Emery--Griffiths (BEG) model is one of the classical spin-one
lattice models of equilibrium statistical mechanics. It was introduced to
describe phase separation and the $\lambda$-transition in
${}^3\mathrm{He}$--${}^4\mathrm{He}$ mixtures \cite{BlumeEmeryGriffiths1971}.
Because of its three local states and competing interactions, the model has a
rich phase diagram already at zero temperature.

The zero-temperature phase diagram consists of regions with distinct families
of ground states, separated by coexistence interfaces where different
ground-state structures become degenerate; see \cite{Lima2020,LMPS2023} for the
parametrization used here. In some regions or interfaces there is a unique
ground state, in others finitely many, and in others infinitely many. In the
notation of \cite{Lima2020}, the $DF$ interface is the coexistence line between
the disordered region $D$ and the ferromagnetic region $F$, and it has exactly
three periodic ground states: the homogeneous configurations $\bz$, $\bp$ and
$\bm$. We call $\bz$ and the low-temperature phase associated with it the
disordered state and the disordered phase.

Since the number of periodic ground states is finite, the $DF$ line falls
within the scope of Pirogov--Sinai theory
\cite{PirogovSinai1975,PirogovSinai1976,Zahradnik1984}; this is noted in
\cite{LMPS2023}. The theory reduces the question of which ground states give
rise to low-temperature phases to a comparison of the low-temperature
expansions of the three phases. On the $DF$ line the three ground states have
the same energy, so the comparison is decided by their excitations. This is
the situation studied in general by Bricmont and Slawny
\cite{BricmontSlawny1989}. The purpose of the present paper is to carry out
this comparison on the whole $DF$ line and to describe the resulting Gibbs
measures, including uniqueness among all DLR measures where it holds.

\paragraph{The model on the \texorpdfstring{$DF$}{DF} line.}
Along $DF$ we have $x=-(1+y)/2$ with $y>-1$, and the bond energy can be written
as
\begin{equation}
E_y(s,t)=\frac12(s-t)^2+\frac y2\,(s^2-t^2)^2,\qquad s,t\in\{-1,0,+1\},
\label{eq:intro-identity}
\end{equation}
see \eqref{eq:local-energy}--\eqref{eq:identity} below. Equal spins cost
nothing, a $0$ next to $\pm1$ costs $a(y)=(1+y)/2$, and a $+1$ next to $-1$
costs $2$. Three points of the line are worth singling out.
\begin{itemize}[leftmargin=2em]
\item At $y=0$, $E_0(s,t)=\frac12(s-t)^2$: up to a factor $2$ in the
temperature, this is the Blume--Capel model of
\cite[Chapter~7]{FriedliVelenik2017} at the triple point $h=\lambda=0$ of its
ground-state phase diagram. There the disordered phase is the only stable one at
low temperature and the triple point moves to $\lambda>0$; see the discussion
in \cite[Section~7.6]{FriedliVelenik2017} and the work of Bricmont and Slawny
referred to there \cite{BricmontSlawny1989}. Our results contain this case.
\item At $y=3$, $E_3(s,t)=2\,\mathbf 1_{\{s\neq t\}}$ and the model is the
ferromagnetic three-state Potts model.
\item As $y\downarrow-1$, the line ends at the FAD point $(x,y)=(0,-1)$, where
$E_{-1}(0,\pm1)=0$; there the ground states are infinitely many and the
zero-temperature limit of the model is the Widom--Rowlinson lattice gas at
activity one \cite{LMPS2023,LimaFAD}.
\end{itemize}

\paragraph{Heuristics.}
The disordered state has two one-site excitations, $0\to\pm1$, each of energy
$za(y)$, where $z=2d$. Each ferromagnetic state has one excitation of energy
$za(y)$ (to $0$) and one of energy $2z$ (to the opposite spin). The leading
low-temperature comparison is therefore governed by
$e^{-\beta za(y)}-e^{-2\beta z}$. For $-1<y<3$ the two excitation energies of
the disordered state are the lowest ones and there are two of them against one:
the selection is entropic and favours $\bz$. For $y>3$ the excitation of energy
$2z<za(y)$ favours $\bp$ and $\bm$: the selection is energetic. The two scales
coincide exactly at the Potts point $y=3$.

\paragraph{Results.}
For a finite set $D\subset\Z^d$ and $q\in\{0,+,-\}$, let $\Xi_\beta(D\mid q)$
be the partition function in $D$ with boundary condition $\bq$, including all
bonds that meet $D$; see \eqref{eq:Xi}. Our first result holds at every
temperature.

\begin{mainthm}[Comparison of boundary conditions]
\label{thm:A}
Let $y>-1$, $\beta>0$ and let $D\subset\Z^d$ be finite. Then
\begin{align*}
\Xi_\beta(D\mid0)&\ge\Xi_\beta(D\mid+)=\Xi_\beta(D\mid-) &&\text{if } y\le3,\\
\Xi_\beta(D\mid0)&\le\Xi_\beta(D\mid+)=\Xi_\beta(D\mid-) &&\text{if } y\ge3 .
\end{align*}
\end{mainthm}

The proof (Proposition~\ref{prop:comparison}) expands each Boltzmann factor
into three nonnegative terms; at $y=3$ the expansion is the Fortuin--Kasteleyn
representation of the Potts model. Theorem~\ref{thm:A} shows directly that the
contour weights of Lebowitz and Mazel \cite{LebowitzMazel1997} for the
favoured labels are bounded by their bare Boltzmann factors. The low-temperature
expansion of the pressure then excludes the other labels, and we obtain the
following description of the Gibbs measures. We write $\mu_\beta^q$ for the
limit of the finite-volume Gibbs measures with boundary condition $\bq$, when
it exists, and $\Ginv(\beta,y)$ for the set of translation-invariant Gibbs
measures.

\begin{mainthm}[Gibbs measures at low temperature]
\label{thm:B}
Fix $d\ge2$ and $y>-1$. There exists $\beta_0=\beta_0(d,y)<\infty$ such that for
every $\beta\ge\beta_0$ the following holds.
\begin{enumerate}[label=\textup{(\roman*)},leftmargin=2em]
\item If $-1<y<3$, there is exactly one Gibbs measure, namely $\mu_\beta^0$.
This is uniqueness among all DLR measures, without any assumption of
translation invariance.
\item If $y>3$, then $\mu_\beta^+\neq\mu_\beta^-$ and
$\Ginv(\beta,y)=\{t\mu_\beta^++(1-t)\mu_\beta^-:\ 0\le t\le1\}$.
\item If $y=3$, the measures $\mu_\beta^0,\mu_\beta^+,\mu_\beta^-$ are distinct
and $\Ginv(\beta,3)$ is their convex hull.
\end{enumerate}
Moreover, $\mu_\beta^q\Rightarrow\delta_{\bq}$ as $\beta\to\infty$ for each
label $q$ appearing above. Finally, if $d=2$ and $y=3$, every Gibbs measure is a
convex combination of $\mu_\beta^0,\mu_\beta^+,\mu_\beta^-$ for every $\beta$
with $2\beta>\log(1+\sqrt3)$.
\end{mainthm}

Theorem~\ref{thm:B} is proved in Section~\ref{sec:gibbs}. Part (i) uses the
uniqueness theorem of Lebowitz and Mazel \cite{LebowitzMazel1997}; parts (ii)
and (iii) use the completeness of the Pirogov--Sinai phase diagram, due to
Zahradn\'ik \cite{Zahradnik1984}, in the form stated in
\cite[Theorem~7.46]{FriedliVelenik2017} for all translation-invariant Gibbs
measures; see Section~\ref{sec:ti}. The two-dimensional statement at $y=3$ is
the theorem of
Coquille, Duminil-Copin, Ioffe and Velenik
\cite{CoquilleDuminilCopinIoffeVelenik2014}. The model-specific inputs are
Theorem~\ref{thm:A}, the exact energies of finite defects
(Section~\ref{sec:defects}) and the Peierls condition in the contour convention
of \cite{LebowitzMazel1997} (Section~\ref{sec:contours}). In
Section~\ref{sec:fernandez} we also compute the leading terms of the truncated
free energies of Fern\'andez \cite{Fernandez1997}; they select the same labels
and give explicit control of the phases.

All our temperature thresholds are pointwise in $y$, and they degenerate as
$y\to3$ and as $y\to-1$. Near $y=3$ this is a limitation of the method; the
limit $y\to-1$ connects the $DF$ line with the FAD point. We return to both in
Section~\ref{sec:conclusion}.

\paragraph{Organization.}
Section~\ref{sec:model} introduces the model and its ground states.
Section~\ref{sec:defects} computes the energies of finite defects.
Section~\ref{sec:comparison} proves Theorem~\ref{thm:A}.
Section~\ref{sec:contours} recalls the contours of \cite{LebowitzMazel1997} and
proves the Peierls condition. Section~\ref{sec:stable} identifies the stable
ground states. Section~\ref{sec:fernandez} treats the truncated free energies of
\cite{Fernandez1997}, Section~\ref{sec:gibbs} proves Theorem~\ref{thm:B}, and
Section~\ref{sec:conclusion} discusses open problems.

% ============================================================
\section{Model and ground states}
\label{sec:model}
% ============================================================

We consider the BEG model on $\Z^d$, $d\ge2$, with spins
$\sigma_i\in\{-1,0,+1\}$ and coordination number $z=2d$. Following
\cite{Lima2020}, the zero-field formal Hamiltonian is
\begin{equation}
H(\sigma)
=
-\sum_{\langle i,j\rangle}
\left[
\sigma_i\sigma_j
+y\sigma_i^2\sigma_j^2
+x(\sigma_i^2+\sigma_j^2)
\right]
=:\sum_{\langle i,j\rangle}E(\sigma_i,\sigma_j),
\label{eq:BEG-Hamiltonian}
\end{equation}
where $x,y\in\mathbb R$ and the sums run over nearest-neighbour bonds. The
zero-temperature coexistence line between the disordered and the ferromagnetic
regions is
\begin{equation}
DF=\{(x,y):1+2x+y=0,\ x<0\}.
\label{eq:DF-line}
\end{equation}
Along $DF$ we have $x=-(1+y)/2$ and $y>-1$. Set
\begin{equation}
a=a(y)=\frac{1+y}{2}>0,
\qquad
m=m(y)=\min\{a(y),2\}>0.
\label{eq:a}
\end{equation}
On the $DF$ line the bond energy is
\begin{equation}
E(s,t)=E_y(s,t)
=-st-ys^2t^2+a(y)(s^2+t^2),
\label{eq:local-energy}
\end{equation}
and a direct check of the nine pairs gives
\begin{equation}
E_y(s,t)=\frac12(s-t)^2+\frac y2\,(s^2-t^2)^2 .
\label{eq:identity}
\end{equation}
Thus
\begin{equation}
E(0,0)=E(+,+)=E(-,-)=0,
\qquad
E(0,\pm)=a,
\qquad
E(+,-)=2 .
\label{eq:bond-energies}
\end{equation}
In particular $E(s,t)\ge0$, with equality exactly when $s=t$, and every
discordant bond has energy at least $m$.

For configurations $\sigma,\eta\in\{-1,0,+1\}^{\Z^d}$ that differ on a finite
set $D(\sigma,\eta)=\{i:\sigma_i\neq\eta_i\}$, the energy of $\sigma$ relative to
$\eta$ is
\begin{equation}
H(\sigma,\eta)
:=
\sum_{\substack{\langle i,j\rangle\\ \{i,j\}\cap D(\sigma,\eta)\ne\varnothing}}
\bigl[E(\sigma_i,\sigma_j)-E(\eta_i,\eta_j)\bigr].
\label{eq:relative-energy}
\end{equation}
A configuration $\eta$ is a \emph{ground state} if $H(\sigma,\eta)\ge0$ for every
$\sigma$ that differs from $\eta$ on a finite set. For $q\in\{0,+,-\}$ we write
$\bq$ for the constant configuration equal to $q$.

\begin{lemma}[Periodic ground states]
\label{lem:ground-states}
For every $y>-1$, the periodic ground states of the model on the $DF$ line are
$\bz$, $\bp$ and $\bm$.
\end{lemma}

\begin{proof}
Since all bond energies of a constant configuration vanish and $E\ge0$, every
finite perturbation of $\bq$ has nonnegative relative energy, so $\bz,\bp,\bm$
are ground states.

Let $\eta$ be periodic and nonconstant, with fundamental period cell $Q_\eta$.
Assign each bond to one of its endpoints by a fixed translation-covariant rule.
Since $\eta$ is nonconstant and periodic, at least one discordant bond is
assigned to each period cell, and its energy is at least $m$. Hence the energy
density of $\eta$ is at least $m/|Q_\eta|>0$, and for cubes $\Lambda_n$,
\[
\sum_{\substack{\langle i,j\rangle\\ i,j\in\Lambda_n}}E(\eta_i,\eta_j)
\ge \frac{m}{|Q_\eta|}\,|\Lambda_n|-O(|\partial\Lambda_n|).
\]
Let $\sigma^{(n)}$ be equal to a constant $q$ in $\Lambda_n$ and to $\eta$
outside. All bonds inside $\Lambda_n$ then have zero energy, and the bonds
crossing $\partial\Lambda_n$ contribute $O(|\partial\Lambda_n|)$. Therefore
$H(\sigma^{(n)},\eta)\le-\frac{m}{|Q_\eta|}|\Lambda_n|+O(|\partial\Lambda_n|)<0$
for $n$ large, and $\eta$ is not a ground state.
\end{proof}

% ============================================================
\section{Finite defects and the excitation spectrum}
\label{sec:defects}
% ============================================================

Let $q\in\{0,+,-\}$ and let $\sigma$ be a finite perturbation of $\bq$, with
defect set $S=D_q(\sigma)=\{x:\sigma_x\ne q\}$. Let $\partial S$ be the set of
bonds with exactly one endpoint in $S$; bonds with both endpoints in $S$ are
called internal. Since $E(q,q)=0$, $H(\sigma,\bq)$ is the sum of the energies
of the bonds meeting $S$.

For $q=0$, the spins in $S$ are $\pm1$, every bond of $\partial S$ costs $a$,
and an internal bond costs $2$ if its endpoints have opposite signs and $0$
otherwise:
\begin{equation}
H(\sigma,\bz)=a\,|\partial S|+2N_{\mathrm{op}}(\sigma)\ \ge\ a\,|\partial S|,
\label{eq:E0}
\end{equation}
where $N_{\mathrm{op}}$ is the number of internal bonds with opposite signs.
For $q=+$, the spins in $S$ are $0$ or $-1$. Let $N_0^\partial$ and $N_-^\partial$
be the numbers of bonds of $\partial S$ whose endpoint in $S$ carries $0$ and
$-1$, respectively, and let $N_{0-}$ be the number of internal bonds joining
$0$ and $-1$. Then
\begin{equation}
H(\sigma,\bp)=a\,N_0^\partial+2N_-^\partial+a\,N_{0-}\ \ge\ m\,|\partial S|.
\label{eq:EF}
\end{equation}
Both bounds are sharp: they are attained when $\sigma$ is constant on $S$ (equal
to $\pm1$ for $q=0$, and to $0$ or $-1$, according to which of $a$ and $2$ is
smaller, for $q=+$). The case $q=-$ follows by spin flip. Formulas
\eqref{eq:E0} and \eqref{eq:EF} do not require $S$ to be connected.

\begin{lemma}[Boundary of a finite set]
\label{lem:boundary}
If $S\subset\Z^d$ is finite and $|S|\ge2$, then $|\partial S|\ge2(z-1)$, with
equality for two nearest-neighbour sites.
\end{lemma}

\begin{proof}
Let $N_i(S)$ be the number of lines parallel to the $i$-th coordinate axis that
meet $S$. On each such line, the first and the last site of $S$ have an outgoing
bond along the line, and bonds on different lines are different; hence
$|\partial S|\ge2\sum_iN_i(S)$. Let $x\neq x'$ be two sites of $S$ and let $k$ be
a coordinate in which they differ. For $i\neq k$, the sites $x$ and $x'$ lie on
different lines parallel to the $i$-th axis, so $N_i(S)\ge2$, while $N_k(S)\ge1$.
Thus $\sum_iN_i(S)\ge2(d-1)+1=z-1$. For a nearest-neighbour pair all these
inequalities are equalities.
\end{proof}

For $q\in\{0,+,-\}$ put $m_0=a$ and $m_\pm=m$, and
\begin{equation}
E_{2,q}=2m_q(z-1).
\label{eq:E2}
\end{equation}

\begin{proposition}[Excitation spectrum]
\label{prop:spectrum}
Let $q\in\{0,+,-\}$ and let $\sigma\neq\bq$ be a finite perturbation of $\bq$.
\begin{enumerate}[label=\textup{(\alph*)},leftmargin=2em]
\item If $|D_q(\sigma)|=1$, then $H(\sigma,\bz)=za$ when $q=0$; and, for $q=\pm$,
$H(\sigma,\bq)=za$ if the changed spin is $0$, and $H(\sigma,\bq)=2z$ if it is
$-q$.
\item If $|D_q(\sigma)|\ge2$, then $H(\sigma,\bq)\ge E_{2,q}$.
\end{enumerate}
\end{proposition}

\begin{proof}
Part (a) is a direct count over the $z$ bonds at the changed site. Part (b)
follows from \eqref{eq:E0}, \eqref{eq:EF} and Lemma~\ref{lem:boundary}.
\end{proof}

For $y\neq3$ we let $\Delta_q$ be the smallest excitation energy of $\bq$,
$n_q$ the number of one-site excitations that realize it, and $\delta_q$ the
gap to the next energy level:
\begin{equation}
\begin{array}{c|ccc}
 & \Delta_q & n_q & \delta_q\\ \hline
q=0 & za & 2 & a(z-2)\\
q=\pm,\ -1<y<3 & za & 1 & \min\{z(2-a),\,a(z-2)\}\\
q=\pm,\ y>3 & 2z & 1 & \min\{z(a-2),\,2(z-2)\}
\end{array}
\label{eq:table}
\end{equation}
Since $z\ge4$, all the gaps are positive. By Proposition~\ref{prop:spectrum},
every finite perturbation $\sigma\neq\bq$ satisfies
$H(\sigma,\bq)\ge\Delta_q$, and every such $\sigma$ other than the $n_q$
minimal one-site excitations satisfies $H(\sigma,\bq)\ge\Delta_q+\delta_q$.
Indeed, $\Delta_q=zm_q$, so for $|D_q(\sigma)|\ge2$ one has
$H(\sigma,\bq)-\Delta_q\ge E_{2,q}-\Delta_q=m_q(z-2)$; the other entries of the
table compare the two one-site energies $za$ and $2z$. For every $y>-1$,
including $y=3$, every finite perturbation $\sigma\ne\bq$ satisfies
$H(\sigma,\bq)\ge zm_q$, and
\begin{equation}
2zm_q>E_{2,q}.
\label{eq:two-defects}
\end{equation}

% ============================================================
\section{A comparison of boundary conditions at all temperatures}
\label{sec:comparison}
% ============================================================

For a finite set $D\subset\Z^d$, let $\mathcal B_D$ be the set of bonds that
meet $D$. For $q\in\{0,+,-\}$ and $\beta>0$ put
\begin{equation}
\Xi_\beta(D\mid q)
=\sum_{\sigma_D\in\{-1,0,1\}^D}
\exp\Bigl\{-\beta\sum_{\langle i,j\rangle\in\mathcal B_D}E(\sigma_i,\sigma_j)\Bigr\},
\qquad \sigma\equiv q\ \text{off } D .
\label{eq:Xi}
\end{equation}
Since $E(q,q)=0$, this is the sum of $e^{-\beta H(\sigma,\bq)}$ over the
configurations that coincide with $\bq$ off $D$.

\begin{proposition}[Theorem~\ref{thm:A}]
\label{prop:comparison}
For every $y>-1$, $\beta>0$ and finite $D\subset\Z^d$,
\begin{align*}
\Xi_\beta(D\mid0)&\ge\Xi_\beta(D\mid+)=\Xi_\beta(D\mid-) &&\text{if } y\le3,\\
\Xi_\beta(D\mid0)&\le\Xi_\beta(D\mid+)=\Xi_\beta(D\mid-) &&\text{if } y\ge3.
\end{align*}
In particular the three partition functions coincide at $y=3$.
\end{proposition}

\begin{proof}
The equality $\Xi_\beta(D\mid+)=\Xi_\beta(D\mid-)$ follows from spin-flip
symmetry. In both cases below we expand $\prod_{b\in\mathcal B_D}e^{-\beta E(\sigma_b)}$
over labellings $\ell:\mathcal B_D\to\{1,2,3\}$, obtaining
$\Xi_\beta(D\mid q)=\sum_\ell c(\ell)\,N_q(\ell)$ with weights $c(\ell)\ge0$ that
do not depend on $q$, where $N_q(\ell)$ is the number of configurations
$\sigma_D$ which, together with $\sigma\equiv q$ off $D$, satisfy the constraints
imposed by $\ell$. It then suffices to compare $N_0(\ell)$ and $N_\pm(\ell)$ for
each fixed $\ell$.

Let $\partial^{\mathrm{ex}}D$ be the set of sites outside $D$ adjacent to $D$,
and let $w_2=e^{-2\beta}$ and $w_a=e^{-\beta a}$.

\emph{Case $y\le3$.} Then $a\le2$, so $w_2\le w_a$, and for all $s,s'$,
\[
e^{-\beta E(s,s')}
=w_2+(w_a-w_2)\,\mathbf 1_{\{\{s,s'\}\ne\{+,-\}\}}+(1-w_a)\,\mathbf 1_{\{s=s'\}},
\]
as one checks on equal spins, on $\{0,\pm\}$ and on $\{+,-\}$. Label~$1$ imposes
nothing, label~$2$ forbids the pair $\{+,-\}$, and label~$3$ forces equal spins.
Fix $\ell$ and let $R(\ell)$ be the union of the connected components, in the
graph with vertex set $D\cup\partial^{\mathrm{ex}}D$ and the label-$3$ bonds as
edges, that contain a site of $\partial^{\mathrm{ex}}D$. Every site of
$\partial^{\mathrm{ex}}D$ belongs to $R(\ell)$. Under the boundary
condition $\bp$, every admissible configuration equals $+$ on $R(\ell)$. Replace
these values by $0$ and the boundary condition by $\bz$. Label-$3$ bonds inside
$R(\ell)$ still join equal spins, no label-$3$ bond leaves $R(\ell)$, and every
bond with an endpoint in $R(\ell)$ now has a $0$ at that endpoint and therefore
cannot form the forbidden pair $\{+,-\}$. The new configuration is admissible
for the boundary condition $\bz$, and the map is injective because $R(\ell)$
depends only on $\ell$. Hence $N_+(\ell)\le N_0(\ell)$.

\emph{Case $y\ge3$.} Then $w_a\le w_2$, and for all $s,s'$,
\[
e^{-\beta E(s,s')}
=w_a+(w_2-w_a)\,\mathbf 1_{\{s^2=s'^2\}}+(1-w_2)\,\mathbf 1_{\{s=s'\}} .
\]
Label~$2$ now forces $s^2=s'^2$, and label~$3$ forces $s=s'$. Let $R(\ell)$ be
the union of the components, in the graph with vertex set
$D\cup\partial^{\mathrm{ex}}D$ and the bonds with label $2$ or $3$ as edges,
that contain a site of $\partial^{\mathrm{ex}}D$. Under the boundary condition $\bz$,
every admissible configuration equals $0$ on $R(\ell)$, since both labels
propagate the value $0$. Replace these values by $+$ and the boundary condition
by $\bp$. Label-$2$ and label-$3$ bonds inside $R(\ell)$ remain satisfied, and
all bonds leaving $R(\ell)$ have label $1$. The map is injective, so
$N_0(\ell)\le N_+(\ell)$.
\end{proof}

\begin{remark}
\label{rem:FK}
At $y=3$ we have $w_2=w_a$, the middle term disappears, and
$e^{-\beta E(s,s')}=e^{-2\beta}+(1-e^{-2\beta})\mathbf 1_{\{s=s'\}}$ is the
Fortuin--Kasteleyn expansion of the three-state Potts model at
$\beta_{\mathrm{Potts}}=2\beta$. For $y\ne3$, the expansions above are
three-label deformations of it in the two possible directions. The proposition
holds for every finite set $D$, so it applies in particular to the partition
functions in the interiors of contours, with constant boundary conditions,
that enter the contour weights of Section~\ref{sec:stable}. The proof uses only
the decomposition of each bond factor with nonnegative coefficients, so it
holds verbatim if $\beta$ is replaced by bond-dependent inverse temperatures
$\beta_b\ge0$; this covers any convention in which some bonds at the boundary
of $D$ carry a different weight.
\end{remark}

% ============================================================
\section{Contours and the Peierls condition}
\label{sec:contours}
% ============================================================

We use the contour representation of Lebowitz and Mazel
\cite[Section~2]{LebowitzMazel1997}. For a site $x$ let
$Q_2(x)=x+\{-1,0,1\}^d$ be the lattice cube of linear size $2$ centred at $x$.
Given a configuration $\sigma$, the site $x$ is \emph{$q$-correct} if
$\sigma\equiv q$ on $Q_2(x)$, and \emph{incorrect} if it is $q$-correct for no
$q$, that is, if $\sigma$ is not constant on $Q_2(x)$. For a configuration
that is constant outside a finite set, the supports $\tilde\gamma$ of the
contours are the connected components of the set of incorrect sites, and a
contour is a pair $\gamma=(\tilde\gamma,\sigma_{\tilde\gamma})$. The
complement of $\tilde\gamma$ consists of the exterior $\operatorname{Ext}\gamma$
and the interior components $\operatorname{Int}_j\gamma$; the correct sites of
each component adjacent to $\tilde\gamma$ are correct for a common label, which
defines the exterior label $q(\gamma)$ and the interior labels $I_j(\gamma)$
\cite[(13)]{LebowitzMazel1997}. The canonical configuration $\sigma^\gamma$
equals $\sigma$ on $\tilde\gamma$, $I_j(\gamma)$ on $\operatorname{Int}_j\gamma$
and $q(\gamma)$ on $\operatorname{Ext}\gamma$. All the results imported from
\cite{LebowitzMazel1997} refer to the contours of that paper. The lemmas below
hold whether connectivity is understood in the nearest-neighbour or in the
$\ell^\infty$ sense, so they apply to that convention in either case.

The Hamiltonian is localized on unit cubes $Q_1$ (cubes of linear size $1$,
with $2^d$ sites) by
\begin{equation}
U(\sigma_{Q_1})=2^{1-d}\sum_{b\subset Q_1}E(\sigma_b),
\label{eq:U}
\end{equation}
the sum running over the nearest-neighbour bonds of $Q_1$. Each bond belongs to
exactly $2^{d-1}$ unit cubes, so the total energy is the sum of $U$ over all
unit cubes; $U\ge0$, with equality exactly on monochromatic cubes. As in
\cite[(3)--(4)]{LebowitzMazel1997}, the energy of a contour is
\begin{equation}
H(\gamma)=\sum_{Q_1\subset\tilde\gamma}U(\sigma_{Q_1}).
\label{eq:contour-energy-def}
\end{equation}

\begin{lemma}[Incorrect sites and discordant bonds]
\label{lem:incorrect}
Let $\sigma$ be constant outside a finite set.
\begin{enumerate}[label=\textup{(\alph*)},leftmargin=2em]
\item If $b$ is a discordant bond, every vertex of every unit cube containing $b$
is incorrect, and these vertices are connected through bonds of those cubes.
\item If $x$ is incorrect, then $Q_2(x)$ contains a discordant bond, and for
every discordant bond $b\subset Q_2(x)$ the site $x$ is joined to both endpoints
of $b$ by a nearest-neighbour path of incorrect sites.
\end{enumerate}
Consequently, a discordant bond, all unit cubes containing it, and every
incorrect site $x$ with $b\subset Q_2(x)$ lie in the same contour support.
\end{lemma}

\begin{proof}
(a) Let $b=\{e,e'\}$ and let $w$ be a vertex of a unit cube containing $b$. Then
$\|w-e\|_\infty\le1$ and $\|w-e'\|_\infty\le1$, so $b\subset Q_2(w)$ and $\sigma$
is not constant on $Q_2(w)$. The vertices of a unit cube are connected through
its bonds.

(b) Since $\sigma$ is not constant on the connected set $Q_2(x)$, it contains a
discordant bond. Let $b=\{e,e'\}\subset Q_2(x)$ be any discordant bond, with
$e'=e\pm e_k$. Walk from $x$ to $e$ changing
one coordinate at a time by one unit. Every site $w$ on the way satisfies
$w_j\in\{x_j,e_j\}$ for all $j$. Hence $|w_j-e_j|\le1$ for all $j$,
$|w_j-e'_j|=|w_j-e_j|\le1$ for $j\ne k$, and
$|w_k-e'_k|\le\max\{|x_k-e'_k|,|e_k-e'_k|\}\le1$. So $b\subset Q_2(w)$ and $w$ is
incorrect. Finally, $e$ and $e'$ are adjacent incorrect sites.
\end{proof}

\begin{lemma}[Contour energy]
\label{lem:contour-energy}
Let $\gamma$ be a contour with exterior label $q$, and let $\mathcal B(\gamma)$
be the set of discordant bonds with both endpoints in $\tilde\gamma$. Then
\begin{equation}
H(\gamma)=\sum_{b\in\mathcal B(\gamma)}E(\sigma_b)=H(\sigma^\gamma,\bq).
\label{eq:contour-energy}
\end{equation}
\end{lemma}

\begin{proof}
A unit cube contributes to \eqref{eq:contour-energy-def} only through its
discordant bonds. A discordant bond inside a cube $Q_1\subset\tilde\gamma$
belongs to $\mathcal B(\gamma)$, and conversely, by
Lemma~\ref{lem:incorrect}(a), all $2^{d-1}$ unit cubes containing a bond of
$\mathcal B(\gamma)$ lie in $\tilde\gamma$. This gives the first equality.

For the second, let $u\notin\tilde\gamma$ be adjacent to $v\in\tilde\gamma$. Then
$u$ is correct, since otherwise it would belong to $\tilde\gamma$; hence
$\sigma$ is constant on $Q_2(u)\ni v$, and $\sigma^\gamma_u$, the label of the
component of $u$, equals $\sigma_u=\sigma_v$. So no bond between $\tilde\gamma$
and its complement is discordant for $\sigma^\gamma$, and $\sigma^\gamma$ is
constant on each component of the complement. The discordant bonds of
$\sigma^\gamma$ are therefore exactly those of $\mathcal B(\gamma)$, and the
second equality follows from $E(r,r)=0$.
\end{proof}

\begin{proposition}[Peierls condition]
\label{prop:peierls}
Every contour satisfies
\[
H(\gamma)\ge\tau(y)\,|\tilde\gamma|,
\qquad
\tau(y)=\frac{m(y)}{2\cdot3^{d-1}} .
\]
\end{proposition}

\begin{proof}
For every $x\in\tilde\gamma$ choose a discordant bond $b(x)\subset Q_2(x)$. By
Lemma~\ref{lem:incorrect}(b), $b(x)\in\mathcal B(\gamma)$. A bond $b$ lies in
$Q_2(x)$ for exactly $2\cdot3^{d-1}$ sites $x$ (two choices of the coordinate
along $b$ and three for each of the others), so
$|\tilde\gamma|\le2\cdot3^{d-1}|\mathcal B(\gamma)|$. Each bond of
$\mathcal B(\gamma)$ has energy at least $m(y)$, and
Lemma~\ref{lem:contour-energy} gives the claim.
\end{proof}

\begin{corollary}[Low-lying contours]
\label{cor:low-contours}
Let $y\neq3$ and let $\gamma$ be a contour with exterior label $q$. Then
$H(\gamma)\ge\Delta_q$. If $H(\gamma)<\Delta_q+\delta_q$, then $\gamma$ is one of
the $n_q$ one-site contours: for some site $u$ and some colour $r$ realizing
$\Delta_q$, the support is $Q_2(u)$ and $\sigma$ equals $r$ at $u$ and $q$ on
$Q_2(u)\setminus\{u\}$. One-site contours have no interior components.
\end{corollary}

\begin{proof}
The canonical configuration $\sigma^\gamma$ is a finite perturbation of $\bq$,
and $\sigma^\gamma\ne\bq$ because $\tilde\gamma$ contains a discordant bond. By
Lemma~\ref{lem:contour-energy} and Proposition~\ref{prop:spectrum},
$H(\gamma)\ge\Delta_q$, and if $H(\gamma)<\Delta_q+\delta_q$ then $\sigma^\gamma$
differs from $\bq$ at a single site $u$, where it takes a colour $r$ realizing
$\Delta_q$. The discordant bonds of $\sigma^\gamma$ are then the $z$ bonds at $u$,
and by Lemma~\ref{lem:contour-energy} they all belong to $\mathcal B(\gamma)$; in
particular $u\in\tilde\gamma$ and every neighbour of $u$ carries the value $q$
in $\sigma$. By Lemma~\ref{lem:incorrect}(b), every $x\in\tilde\gamma$ has a
discordant bond of $\mathcal B(\gamma)$, hence a bond at $u$, inside $Q_2(x)$, so
$\tilde\gamma\subset Q_2(u)$. Conversely, if $\|x-u\|_\infty\le1$, then $Q_2(x)$
contains $u$ and at least one neighbour of $u$, so $x$ is incorrect and, being
connected to $u$, belongs to $\tilde\gamma$. Thus $\tilde\gamma=Q_2(u)$. Since
$d\ge2$, the complement of a cube is connected, so there are no interior
components.
\end{proof}

\paragraph{The setting of \cite{LebowitzMazel1997}.}
The interaction is translation invariant, of finite range, with finite spin
space and finitely many periodic ground states
(Lemma~\ref{lem:ground-states}), and it satisfies the Peierls condition of
Proposition~\ref{prop:peierls}, which is the condition
\cite[(5)]{LebowitzMazel1997}. The results of \cite{LebowitzMazel1997} are
formulated for a family $H_0+\lambda_1H_1+\lambda_2H_2$ of perturbations that
remove the degeneracy of the three ground states
\cite[(6)]{LebowitzMazel1997}. We take $H_0$ to be the Hamiltonian on the $DF$
line, $H_1=-\sum_x\sigma_x$ and $H_2=-\sum_x\sigma_x^2$. These perturbations
change the specific energies of $(\bp,\bz,\bm)$ by
$(-\lambda_1-\lambda_2,\,0,\,\lambda_1-\lambda_2)$; the two differences relative
to $\bz$ have coefficient matrix
$\left(\begin{smallmatrix}-1&-1\\1&-1\end{smallmatrix}\right)$, of determinant
$2\ne0$. All the statements below concern the point $\lambda_1=\lambda_2=0$.

% ============================================================
\section{Stable ground states}
\label{sec:stable}
% ============================================================

For a finite set $V$ and a configuration $\bar\sigma$ outside $V$, let
$\Xi(V\mid\bar\sigma)$ be the partition function in $V$ with boundary condition
$\bar\sigma$; for constant boundary conditions it is the function
\eqref{eq:Xi}. For a contour $\gamma$ with exterior label $q$, Lebowitz and
Mazel define the weight
\begin{equation}
W_q(\gamma)=e^{-\beta H(\gamma)}
\prod_j
\frac{\Xi(\operatorname{Int}_j^*\gamma\mid I_j(\gamma))}
{\Xi(\operatorname{Int}_j^*\gamma\mid q)},
\label{eq:LM-weight}
\end{equation}
where $A^*$ is the set of sites of $A$ not adjacent to $A^c$
\cite[(16)--(17)]{LebowitzMazel1997}. The ratios involve the physical
partition functions with constant boundary conditions. The ground state $\bq$
is called \emph{stable} if
\begin{equation}
W_q(\gamma)\le\exp\bigl[-\tfrac13\beta\tau|\tilde\gamma|\bigr]
\label{eq:LM-stable}
\end{equation}
for every contour $\gamma$ with exterior label $q$
\cite[(18)]{LebowitzMazel1997}, with $\tau=\tau(y)$ from
Proposition~\ref{prop:peierls}. For $\beta$ large, at least one ground state is
stable \cite{LebowitzMazel1997,Zahradnik1984}; in our case this also follows
from Theorem~\ref{thm:stable} below. In \eqref{eq:LM-weight}, numerator and
denominator are partition functions of the same finite region with constant
boundary conditions, so Proposition~\ref{prop:comparison} applies to them; see
also Remark~\ref{rem:FK}.

The pressure $p(\beta)=\lim_V|V|^{-1}\log\Xi(V\mid q)$, along cubes, exists and
does not depend on $q$, because changing the constant boundary condition changes
$\log\Xi(V\mid q)$ by $O(|\partial V|)$.

\begin{lemma}[Pressure along stable labels]
\label{lem:pressure}
Let $y\ne3$ and $q\in\{0,+,-\}$, and let $\beta_j\to\infty$ be a sequence along
which $\bq$ is stable. Then
\[
p(\beta_j)=n_q\,e^{-\beta_j\Delta_q}\bigl(1+o(1)\bigr),
\qquad j\to\infty,
\]
with $\Delta_q$ and $n_q$ from \eqref{eq:table}.
\end{lemma}

\begin{proof}
For a stable label $q$, $\log\Xi(V\mid q)$ is the logarithm of the partition
function of a gas of contours with exterior label $q$ and weights $W_q$,
compatible when their supports are disjoint \cite[(21)]{LebowitzMazel1997}, and
this gas has a convergent cluster expansion \cite[(22)--(24)]{LebowitzMazel1997},
\cite{KoteckyPreiss1986}. Consequently
\begin{equation}
p(\beta)=\sum_{\pi:\,0\in S(\pi)}\frac{\Phi_{q,\beta}(\pi)}{|S(\pi)|},
\qquad S(\pi)=\bigcup_{\gamma\in\pi}\tilde\gamma,
\label{eq:anchored}
\end{equation}
where $\pi$ runs over clusters, repetitions included, and
$\Phi_{q,\beta}(\pi)$ is the product of the weights $W_q$ of its contours times
its Ursell coefficient.

The number of contours with $|\tilde\gamma|=n$ whose support contains a fixed
site is at most $A_d^n$, $A_d=3(3^d-1)^2$: a connected set of $n$ sites
containing a given site can be encoded by a walk of length $2(n-1)$ in a graph
of degree at most $3^d-1$, and there are at most $3^n$ spin assignments. Since
incompatible contours have intersecting supports, the Koteck\'y--Preiss criterion
\cite{KoteckyPreiss1986} holds, for $\beta_*$ large enough, for the activities
$u_*(\gamma)=e^{-\beta_*\tau|\tilde\gamma|/3}$, and
$C_*:=\sum_{\pi:0\in S(\pi)}|\Phi_{u_*}(\pi)|<\infty$, where $\Phi_{u_*}$ is
defined with the activities $u_*$. If $\beta\ge\beta_*$ and $\bq$ is stable,
\eqref{eq:LM-stable} gives
$|\Phi_{q,\beta}(\pi)|\le|\Phi_{u_*}(\pi)|e^{-(\beta-\beta_*)\tau n(\pi)/3}$ with
$n(\pi)=\sum_{\gamma\in\pi}|\tilde\gamma|$. Hence, for every integer
$K>3\Delta_q/\tau$,
\[
\sum_{\substack{\pi:\,0\in S(\pi)\\ n(\pi)\ge K}}
\frac{|\Phi_{q,\beta}(\pi)|}{|S(\pi)|}
\le C_*\,e^{-(\beta-\beta_*)\tau K/3}=o\bigl(e^{-\beta\Delta_q}\bigr),
\]
uniformly over the inverse temperatures at which $\bq$ is stable.

Only finitely many clusters with $0\in S(\pi)$ have $n(\pi)<K$. For a fixed
finite set $D$ and a constant boundary condition $r$, every configuration other
than $\mathbf r$ has energy at least $m$, so
$1\le\Xi(D\mid r)\le1+3^{|D|}e^{-\beta m}$; hence
$W_q(\gamma)=e^{-\beta H(\gamma)}(1+o(1))$ for each fixed $\gamma$. By
Corollary~\ref{cor:low-contours}, single contours other than the one-site
contours of energy $\Delta_q$ contribute $o(e^{-\beta\Delta_q})$, and clusters
with at least two contours contribute $O(e^{-2\beta\Delta_q})$. The one-site
contours of energy $\Delta_q$ have support $Q_2(u)$ and weight
$e^{-\beta\Delta_q}$; summing over the $3^d$ positions of $u$ with
$0\in Q_2(u)$ cancels the factor $|S(\pi)|^{-1}=3^{-d}$, and the $n_q$ colours
give $n_qe^{-\beta\Delta_q}$.
\end{proof}

\begin{theorem}[Stable ground states]
\label{thm:stable}
Fix $d\ge2$ and $y>-1$.
\begin{enumerate}[label=\textup{(\roman*)},leftmargin=2em]
\item If $y\le3$, the ground state $\bz$ is stable for every $\beta>0$.
\item If $y\ge3$, the ground states $\bp$ and $\bm$ are stable for every $\beta>0$.
\item There is $\beta_1(d,y)<\infty$ such that, for $\beta\ge\beta_1$, $\bp$ and
$\bm$ are not stable if $y<3$, and $\bz$ is not stable if $y>3$.
\end{enumerate}
Consequently, for $\beta\ge\beta_1$ the set of stable labels is $\{0\}$ if
$-1<y<3$ and $\{+,-\}$ if $y>3$; at $y=3$ it is $\{0,+,-\}$ for every $\beta>0$.
\end{theorem}

\begin{proof}
(i)--(ii). By Proposition~\ref{prop:comparison}, every ratio in
\eqref{eq:LM-weight} is at most one for the labels in question, so
$W_q(\gamma)\le e^{-\beta H(\gamma)}\le e^{-\beta\tau|\tilde\gamma|}$ by
Proposition~\ref{prop:peierls}, which implies \eqref{eq:LM-stable}.

(iii). Let $y<3$ and suppose that $\bp$ is stable along a sequence
$\beta_j\to\infty$. Since $\bz$ is stable for every $\beta$,
Lemma~\ref{lem:pressure} applied to both labels gives
$p(\beta_j)=2e^{-\beta_jza}(1+o(1))=e^{-\beta_jza}(1+o(1))$, which is impossible.
By spin-flip symmetry the same holds for $\bm$. Let $y>3$ and suppose that $\bz$
is stable along $\beta_j\to\infty$. Since $\bp$ is stable for every $\beta$, we
get $p(\beta_j)=2e^{-\beta_jza}(1+o(1))=e^{-2\beta_jz}(1+o(1))$, which is
impossible because $za>2z$.
\end{proof}

\begin{remark}
\label{rem:mechanism}
The proof makes the heuristic of the introduction precise. For $y<3$ the
leading coefficients $n_0=2$ and $n_\pm=1$ multiply the same exponential: the
selection is entropic. For $y>3$ the exponentials themselves differ: the
selection is energetic. Parts (i) and (ii) hold at every temperature, but
stability in the sense of \eqref{eq:LM-stable} is useful only at low
temperature, where the contour expansion converges.
\end{remark}

% ============================================================
\section{Truncated free energies}
\label{sec:fernandez}
% ============================================================

In this section we use the contour ensemble and the truncated free energies of
Fern\'andez \cite[Sections~3.3 and~4.1--4.4]{Fernandez1997}. Besides confirming
the selection of Theorem~\ref{thm:stable} in a different formalism, they give an
explicit low-temperature expansion and explicit control of the phases. For
$q\in\{0,+,-\}$ let $f'_q$ be the truncated free-energy density of
\cite[(4.31)--(4.33)]{Fernandez1997} for the constant reference configuration
$\bq$, with the bond energy \eqref{eq:local-energy}. It is defined as
$f'_q=-\lim_\Lambda|\Lambda|^{-1}\log Z'_q(\Lambda)$, where $Z'_q(\Lambda)$ is the
truncated partition function; it carries no factor $1/\beta$, and the term
$\beta e(\bq)$ that it contains vanishes here because the ground-state energies
are zero. We put $\psi_q^{\mathrm F}=-f'_q$, which is normalized like the
pressure $p$ of Section~\ref{sec:stable}. Let
\[
P_0^{(1)}=2e^{-\beta za},
\qquad
P_+^{(1)}=P_-^{(1)}=e^{-\beta za}+e^{-2\beta z}
\]
be the contributions of the one-site excitations.

\begin{lemma}[Expansion of the truncated free energies]
\label{lem:fernandez}
Fix $d\ge2$, $y>-1$ and $q\in\{0,+,-\}$. For every $\varepsilon>0$ there are
$C<\infty$ and $\beta_0<\infty$, depending on $d,y,\varepsilon$, such that for
$\beta\ge\beta_0$
\[
\bigl|\psi_q^{\mathrm F}-P_q^{(1)}\bigr|\le C\exp\{-\beta[E_{2,q}-\varepsilon]\}.
\]
\end{lemma}

\begin{proof}
We use the stable $q$-contours of \cite[Definition~4.4]{Fernandez1997}, with
activities
\[
W_{q,\beta}(\gamma)=e^{-\beta H(\gamma)}
\prod_r\frac{Z^r(\operatorname{Int}_r\gamma)}{Z^q(\operatorname{Int}_r\gamma)},
\]
where the $Z^r$ are the finite-volume partition functions of
\cite[(4.14)]{Fernandez1997}. They differ from the physical partition functions
with boundary condition $\mathbf r$ by a factor $e^{\beta R^r_C}$, where $R^r_C$
is a boundary term computed from the energy of $\mathbf r$; since $E(r,r)=0$
for every $r$, all these terms vanish and $Z^r(C)$ is the physical partition
function. A contour is retained only when each region $\operatorname{Int}_r\gamma$
is $q$-stable, that is,
$Z^r(\operatorname{Int}_r\gamma)/Z^q(\operatorname{Int}_r\gamma)\le
e^{4|\partial\operatorname{Int}_r\gamma|}$
\cite[Definition~4.4 and (4.30)]{Fernandez1997}. Every bond leaving the interior
of $\gamma$ meets its support $\Gamma$, so
$\sum_r|\partial\operatorname{Int}_r\gamma|\le2d|\Gamma|$ and, as in
\cite[(5.19)]{Fernandez1997},
\begin{equation}
|W_{q,\beta}(\gamma)|\le\exp\{-\beta H(\gamma)+8d|\Gamma(\gamma)|\}.
\label{eq:fernandez-majorant}
\end{equation}
Since the interaction is periodic and has a finite nonempty set of periodic
ground states (Lemma~\ref{lem:ground-states}), \cite[Proposition~4.2]{Fernandez1997}
gives the Peierls condition of \cite[Definition~4.1]{Fernandez1997}:
$H(\gamma)\ge J|\Gamma(\gamma)|$ for some $J=J(d,y)>0$. The number of contours whose support has $n$ sites and
contains the origin is at most
\begin{equation}
3^{n+1}(3^d-1)^{2(n-1)}\le B_d^n,
\qquad B_d=9(3^d-1)^2,
\label{eq:fernandez-count}
\end{equation}
counting connected supports, spin assignments and exterior labels; the bound
holds for nearest-neighbour as well as for $\ell^\infty$ connectivity.

Let $\omega^\gamma$ be the canonical configuration of $\gamma$
\cite[(4.15)--(4.16)]{Fernandez1997}. Since the sampling cubes are larger than
the interaction range, every bond meeting a component of
the complement of $\Gamma$ is homogeneous, so every bond of positive energy has
both endpoints in $\Gamma$, and the contour energy $H(\gamma)$ of
\cite[(4.13)]{Fernandez1997} equals $H(\omega^\gamma,\bq)$. By
Proposition~\ref{prop:spectrum}, $H(\gamma)\ge E_{2,q}$ unless $\omega^\gamma$
differs from $\bq$ at a single site.

If $\omega^\gamma$ differs from $\bq$ only at a site $u$, then, with the sampling
cubes $W_a(x)=x+\{-a,\dots,a\}^d$ of \cite{Fernandez1997}, the incorrect sites
form the cube $W_{2a}(u)$, and the support, a union of sampling cubes, is a
cube centred at $u$. Its complement is connected, so the contour has no interior
and is automatically retained, with activity $e^{-\beta H(\gamma)}$; it is
determined by $u$, the new value at $u$ and the exterior label. In the anchored
expansion of the contour free energy \cite[(3.57)]{Fernandez1997}, translation
counting
cancels the factor $|\Gamma|^{-1}$, and summing over the new values gives
exactly $P_q^{(1)}$.

We bound the other single contours. Write $L=E_{2,q}$, choose
$0<\delta<\min\{L,\varepsilon\}$ and put $\theta=\delta/(2L)$. For these contours
$H(\gamma)\ge(1-\theta)L+\theta J|\Gamma(\gamma)|$, so by \eqref{eq:fernandez-majorant} and
\eqref{eq:fernandez-count} their anchored sum is at most
\[
e^{-\beta(L-\delta/2)}\sum_{n\ge1}B_d^n e^{-[\beta\theta J-8d]n}
=O\bigl(e^{-\beta(L-\delta)}\bigr).
\]

For clusters with at least two contours, repetitions included, put
$\Lambda_q=zm_q$, so that $H(\gamma)\ge\Lambda_q$ for every contour. By
\eqref{eq:two-defects} we can fix $0<\eta<\Lambda_q$ with
$2(\Lambda_q-\eta)>E_{2,q}-\varepsilon$. Put
$u_\beta(\gamma)=e^{\beta(\Lambda_q-\eta)}W_{q,\beta}(\gamma)$ on the retained
contours and zero otherwise. Interpolating between $H(\gamma)\ge\Lambda_q$ and
$H(\gamma)\ge J|\Gamma|$ gives
\[
|u_\beta(\gamma)|\le e^{-\beta\eta/2}
\exp\Bigl\{-\Bigl[\frac{\beta\eta J}{2\Lambda_q}-8d\Bigr]|\Gamma(\gamma)|\Bigr\}.
\]
The gas has hard-core incompatibility of supports
\cite[Section~3.3.2 and (4.31)]{Fernandez1997}, and giving zero activity to the
excluded contours does not change the Ursell coefficients. By
\eqref{eq:fernandez-count}, choose $c>0$ such that
$v(\gamma)=e^{-c|\Gamma(\gamma)|}$ satisfies
$\sup_i\sum_{\gamma\ni i}v(\gamma)e^{|\Gamma(\gamma)|}<1/2$. For large $\beta$ we
have $2|u_\beta|\le v$, so the cluster bounds of
\cite[Theorem~3.1 and Corollary~3.4]{Fernandez1997} control the absolute anchored
series with activities $\lambda u_\beta$, uniformly for $|\lambda|\le2$. Writing
this series as $\sum_{n\ge1}b_{n,\beta}\lambda^n$, where $n$ counts contour
occurrences, Cauchy's estimate gives $|b_{n,\beta}|\le C_02^{-n}$. At
$\lambda=e^{-\beta(\Lambda_q-\eta)}$ the terms with $n\ge2$ are
$O(e^{-2\beta(\Lambda_q-\eta)})=O(e^{-\beta(E_{2,q}-\varepsilon)})$. The
retained set and the weights are translation covariant for each $\beta$, so the
anchored formula applies even though the retained set may depend on $\beta$.
\end{proof}

\begin{theorem}[Selected phases]
\label{thm:fernandez}
Fix $d\ge2$ and $y>-1$. There is $\beta_0(d,y)<\infty$ such that for
$\beta\ge\beta_0$:
\begin{enumerate}[label=\textup{(\alph*)},leftmargin=2em]
\item $\psi_+^{\mathrm F}=\psi_-^{\mathrm F}$, and
\[
\psi_0^{\mathrm F}-\psi_+^{\mathrm F}=
\begin{cases}
e^{-\beta za}\,[1+o(1)]>0, & -1<y<3,\\
0, & y=3,\\
-e^{-2\beta z}\,[1+o(1)]<0, & y>3;
\end{cases}
\]
so the labels that minimize the truncated free energy are $0$ if $y<3$, $\pm$
if $y>3$, and all three if $y=3$.
\item For each such label $q$, the finite-volume Gibbs measures with boundary
condition $\bq$ converge to a translation-invariant, exponentially mixing Gibbs
measure $\mu_\beta^q$, and there are $C,\tilde J>0$ independent of $\beta$ such
that, for every function $g$ depending only on the spins in a finite set $B$,
\[
\bigl|\mu_\beta^q(g)-g(\bq)\bigr|\le C\|g\|_\infty|B|\,e^{-\beta\tilde J}.
\]
In particular the measures $\mu_\beta^q$ for distinct selected labels are
distinct, and $\mu_\beta^q\Rightarrow\delta_{\bq}$ as $\beta\to\infty$.
\end{enumerate}
\end{theorem}

\begin{proof}
(a) Spin-flip symmetry gives $\psi_+^{\mathrm F}=\psi_-^{\mathrm F}$. By
Lemma~\ref{lem:fernandez},
$\psi_0^{\mathrm F}-\psi_+^{\mathrm F}=e^{-\beta za}-e^{-2\beta z}
+O(e^{-\beta(E_{2,0}-\varepsilon)}+e^{-\beta(E_{2,\pm}-\varepsilon)})$. For
$y<3$ we have $E_{2,0}=E_{2,\pm}=2a(z-1)>za$, and for $y>3$ we have
$E_{2,0}=2a(z-1)>2z$ and $E_{2,\pm}=4(z-1)>2z$; choosing $\varepsilon$ smaller
than these gaps gives the first and the last case. At $y=3$ the bond energy
$2\,\mathbf 1_{\{s\ne t\}}$ is invariant under all permutations $\pi$ of the
three values. Relabelling maps the contours with exterior label $q$ bijectively
onto those with exterior label $\pi q$, preserving supports, energies and
compatibility, and $Z^{\pi r}(C)=Z^r(C)$. Hence the stability conditions of
\cite[Definition~4.4]{Fernandez1997} and the truncated partition functions
\cite[(4.31)--(4.32)]{Fernandez1997} are preserved, and the three truncated free
energies coincide.

(b) The labels minimizing the truncated free energy are the stable labels of
\cite[(4.34)]{Fernandez1997}, and the claims are \cite[Theorem~4.5]{Fernandez1997}:
part (ii) gives the thermodynamic limit with boundary condition $\bq$ and
the estimate, and part (iii) gives exponential mixing. Applied to
$g=\mathbf 1_{\{\sigma_0=q\}}$, the estimate gives
$\mu_\beta^q(\sigma_0=q)=1-O(e^{-\beta\tilde J})$ and
$\mu_\beta^r(\sigma_0=q)=O(e^{-\beta\tilde J})$ for any other selected label $r$.
\end{proof}

\begin{remark}
\label{rem:same-selection}
The labels selected by the truncated free energies coincide with the stable
labels of Theorem~\ref{thm:stable}, as they should. More generally, the proof of
Theorem~\ref{thm:stable}(iii) applies to any notion of stability under which the
contour weights of a stable label satisfy a Peierls bound uniform in $\beta$ and
give a convergent expansion of the physical pressure, since this is all that
Lemma~\ref{lem:pressure} uses. In what follows the two
constructions are related only through the finite-volume Gibbs measures with
constant boundary conditions: the phase generated by a stable ground state in
\cite{LebowitzMazel1997} and the measure $\mu_\beta^q$ of
Theorem~\ref{thm:fernandez} are both the limit of the same finite-volume measures
\cite[(10)--(11)]{LebowitzMazel1997}, so they coincide.
\end{remark}

% ============================================================
\section{Gibbs measures}
\label{sec:gibbs}
% ============================================================

\subsection{\texorpdfstring{Uniqueness for $-1<y<3$}{Uniqueness for -1<y<3}}

\begin{theorem}[Global uniqueness]
\label{thm:uniqueness}
Fix $d\ge2$ and $-1<y<3$. There is $\beta_0(d,y)<\infty$ such that for every
$\beta\ge\beta_0$ the model has exactly one Gibbs measure, namely $\mu_\beta^0$.
\end{theorem}

\begin{proof}
By Theorem~\ref{thm:stable}, for $\beta\ge\beta_1$ the ground state $\bz$ is the
only stable one. The setting of \cite{LebowitzMazel1997} was verified in
Section~\ref{sec:contours}, so the theorem of \cite{LebowitzMazel1997} applies
for $\beta$ larger than some $\beta_0\ge\beta_1$. It gives the limit
$\mu=\mu_\beta^0$ of the finite-volume Gibbs measures with boundary condition
$\bz$ and, for finite $A\subset V$ with $\operatorname{dist}(A,V^c)$ large
enough, the estimate
\[
\bigl|\mu_{V,\bar\sigma}(\sigma_A)-\mu(\sigma_A)\bigr|
\le\exp\bigl[-C_2\operatorname{dist}(A,V^c)\bigr]
\]
for every boundary condition $\bar\sigma$ \cite[(12)]{LebowitzMazel1997}, where
$\mu_{V,\bar\sigma}$ is the finite-volume Gibbs distribution. Let $\nu$ be any
Gibbs measure. By the DLR equations,
$\nu(\sigma_A)=\int\mu_{V,\bar\sigma}(\sigma_A)\,\nu(d\bar\sigma)$, hence
$|\nu(\sigma_A)-\mu(\sigma_A)|\le\exp[-C_2\operatorname{dist}(A,V^c)]$. Letting
$V\uparrow\Z^d$ gives $\nu(\sigma_A)=\mu(\sigma_A)$ for every finite $A$ and every
$\sigma_A$, so $\nu=\mu$.
\end{proof}

\subsection{\texorpdfstring{Translation-invariant Gibbs measures for $y\ge3$}{Translation-invariant Gibbs measures for y>=3}}
\label{sec:ti}
We use the completeness of the Pirogov--Sinai phase diagram, due to
Zahradn\'ik.

\begin{theorem}[Completeness \cite{Zahradnik1984,FriedliVelenik2017}]
\label{thm:completeness}
In the setting of Section~\ref{sec:contours}, there is $\beta_0<\infty$ such that
for $\beta\ge\beta_0$ every translation-invariant Gibbs measure is a convex
combination of the phases generated by the stable ground states.
\end{theorem}

Zahradn\'ik \cite[Section~3.2, Corollary]{Zahradnik1984} proved that every
translation-invariant limit Gibbs state, that is, every translation-invariant
weak limit of finite-volume Gibbs distributions along a van Hove sequence of
simply connected sets with arbitrary boundary conditions, decomposes into the
extremal Gibbs states constructed for the stable ground states. Friedli and
Velenik \cite[Theorem~7.46]{FriedliVelenik2017} state the result in the form
above, for all translation-invariant Gibbs measures, for the Blume--Capel model,
and note that it holds for the general class of models covered by the theory,
to which the present model belongs by Section~\ref{sec:contours}. In
\cite[Section~2]{LebowitzMazel1997} the theorem is quoted in terms of the
stability notion \eqref{eq:LM-stable}, the phase generated by a stable ground
state $\bq$ being the limit $\mu_\beta^q$ of the finite-volume Gibbs measures
with boundary condition $\bq$ \cite[(10)--(11)]{LebowitzMazel1997}. It is stated
there in the form that these phases are the only translation-periodic Gibbs
states; since convex combinations of them are again periodic Gibbs states, the
statement refers to the extremal ones.

\begin{theorem}[Translation-invariant Gibbs measures]
\label{thm:ti}
Fix $d\ge2$ and $y\ge3$. There is $\beta_0(d,y)<\infty$ such that for
$\beta\ge\beta_0$:
\begin{enumerate}[label=\textup{(\roman*)},leftmargin=2em]
\item if $y>3$, then $\mu_\beta^+\ne\mu_\beta^-$ and
$\Ginv(\beta,y)=\{t\mu_\beta^++(1-t)\mu_\beta^-:\ 0\le t\le1\}$;
\item if $y=3$, the measures $\mu_\beta^0,\mu_\beta^+,\mu_\beta^-$ are distinct
and $\Ginv(\beta,3)$ is their convex hull.
\end{enumerate}
In both cases these measures are the extreme points of $\Ginv(\beta,y)$, and the
coefficients of the convex combination are unique.
\end{theorem}

\begin{proof}
By Theorem~\ref{thm:stable}, the stable labels are $\{+,-\}$ for $y>3$ and
$\{0,+,-\}$ for $y=3$, for $\beta\ge\beta_1$. The phases they generate are the
limits $\mu_\beta^q$ with constant boundary conditions, and by
Remark~\ref{rem:same-selection} these are the measures of
Theorem~\ref{thm:fernandez}, which are distinct and exponentially mixing, hence
ergodic under translations and extreme in $\Ginv(\beta,y)$.
Theorem~\ref{thm:completeness} shows that every element of $\Ginv(\beta,y)$ is
a convex combination of them. Distinct ergodic measures are mutually singular,
so the coefficients are unique, and there are no other extreme points.
\end{proof}

\begin{remark}
\label{rem:limit-states}
If only Zahradn\'ik's original formulation of Theorem~\ref{thm:completeness} is
used, the same proof shows that every translation-invariant limit Gibbs state is
a convex combination of $\mu_\beta^+$ and $\mu_\beta^-$ for $y>3$, and of
$\mu_\beta^0$, $\mu_\beta^+$ and $\mu_\beta^-$ for $y=3$.
\end{remark}

At $y=3$ the stability of all three labels also follows directly from the
equality of the three partition functions in Proposition~\ref{prop:comparison}.

\begin{corollary}[All Gibbs measures at the two-dimensional Potts point]
\label{cor:potts-2d}
Let $d=2$, $y=3$ and $2\beta>\log(1+\sqrt3)$. Then every Gibbs measure is of the
form $t_0\mu_\beta^0+t_+\mu_\beta^++t_-\mu_\beta^-$ with $t_0,t_+,t_-\ge0$ and
$t_0+t_++t_-=1$. In particular, every Gibbs measure is translation invariant.
\end{corollary}

\begin{proof}
At $y=3$ the specification is that of the nearest-neighbour three-state
ferromagnetic Potts model with unit coupling at inverse temperature
$\beta_{\mathrm{Potts}}=2\beta$. For $\beta_{\mathrm{Potts}}>\log(1+\sqrt3)$, the
critical value \cite{BeffaraDuminilCopin2012}, all Gibbs measures are convex
combinations of the three pure phases \cite{CoquilleDuminilCopinIoffeVelenik2014},
and these are the limits with constant boundary conditions,
$\mu_\beta^0,\mu_\beta^+,\mu_\beta^-$.
\end{proof}

\begin{remark}[Scope]
\label{rem:scope}
In $d=2$ at $y=3$ the Gibbs measure is unique for $2\beta<\log(1+\sqrt3)$
\cite{BeffaraDuminilCopin2012}, and also at the critical point
$2\beta=\log(1+\sqrt3)$, since the transition of the three-state Potts model is
continuous \cite{DuminilCopinSidoraviciusTassion2017}. For $y>3$ in any dimension, and at
$y=3$ in $d\ge3$, we classify only the translation-invariant Gibbs measures;
completeness does not exclude non-translation-invariant states such as interface
states.
\end{remark}

\subsection{Proof of Theorem~\ref{thm:B}}

Take $\beta_0(d,y)$ to be the largest of the thresholds in
Theorems~\ref{thm:stable}, \ref{thm:fernandez}, \ref{thm:uniqueness}
and~\ref{thm:ti}. Part (i) is Theorem~\ref{thm:uniqueness}, and parts (ii) and
(iii) are Theorem~\ref{thm:ti}. The convergence $\mu_\beta^q\Rightarrow\delta_{\bq}$
follows from Theorem~\ref{thm:fernandez}(b), and the two-dimensional statement
at $y=3$ is Corollary~\ref{cor:potts-2d}, which holds for every $\beta$ with
$2\beta>\log(1+\sqrt3)$.
\qed

% ============================================================
\section{Concluding remarks and open problems}
\label{sec:conclusion}
% ============================================================

On the $DF$ line, the three ground states are selected at low temperature by
their excitations. The model-specific ingredients are the comparison of boundary
conditions of Theorem~\ref{thm:A}, which holds at every temperature, the exact
excitation spectrum of Section~\ref{sec:defects} and the Peierls condition of
Section~\ref{sec:contours}. With them, the general theory gives uniqueness among
all Gibbs measures for $-1<y<3$, and the description of the translation-invariant
Gibbs measures for $y\ge3$. We mention some questions left open.

\paragraph{The limit \texorpdfstring{$y\to3$}{y->3}.} Our thresholds degenerate as
$y\to3$, because the comparison of $e^{-\beta za}$ with $e^{-2\beta z}$ in
Lemma~\ref{lem:pressure} and Theorem~\ref{thm:fernandez} is made at fixed $y$.
This is a limitation of the method. Near $y=3$ the Peierls constant $\tau(y)$
stays bounded away from zero, the three truncated free energies coincide at
$y=3$ by symmetry, and the derivative of $\psi_0^{\mathrm F}-\psi_+^{\mathrm F}$
with respect to $y$ is, to leading order, $-\frac{\beta z}{2}e^{-\beta za}<0$. We
expect that the smooth dependence of the truncated free energies on the
parameters \cite{Zahradnik1984} makes this rigorous, so that the thresholds can
be chosen uniformly near $y=3$ and, at low temperature, the line $y=3$ separates
the two regimes exactly.

\paragraph{The limit \texorpdfstring{$y\to-1$}{y->-1} and the FAD point.} The thresholds also blow up as
$y\to-1$, since the Peierls constant $\tau(y)$ is proportional to $a(y)$. Put
$\kappa=\beta a(y)$. If $\beta\to\infty$ with $\kappa$ fixed, the weights
$e^{-\beta E_y}$ converge to those of the model in which adjacent $+1$ and $-1$
are forbidden and each bond joining $0$ and $\pm1$ costs $\kappa$. For $\kappa=0$
this is the zero-temperature limit at the FAD point, the Widom--Rowlinson lattice
gas at activity one, which has long-range order in high dimension
\cite{PeledSpinka2020} and positive magnetization in every dimension $d\ge89$
\cite{LimaFAD}; in $d=2$, by contrast, the Gibbs measure at the FAD point is unique and the pressure is analytic
at every positive temperature \cite{Lima2D}. For large $\kappa$ the configuration $\bz$ is favoured, as on the
$DF$ line at low temperature. A transition in $\kappa$ is therefore expected, at
least in high dimension; the present results correspond to $\kappa\to\infty$.

\paragraph{Two dimensions, \texorpdfstring{$y>3$}{y>3}.} For the two-dimensional Ising model all Gibbs
measures are translation invariant, by the Aizenman--Higuchi theorem (see
\cite{CoquilleDuminilCopinIoffeVelenik2014} and the references therein), and
the analogue for the Potts model is the result used in
Corollary~\ref{cor:potts-2d}. It would be
interesting to know whether, for $d=2$ and $y>3$, every Gibbs measure is a convex
combination of $\mu_\beta^+$ and $\mu_\beta^-$ at low temperature.

\paragraph{Explicit thresholds.} Our thresholds are not explicit: $\beta_1$ in
Theorem~\ref{thm:stable} comes from an argument by contradiction based on
Lemma~\ref{lem:pressure}, whose error term is not quantified, and the other
thresholds come from the general theory. A quantitative version of
Lemma~\ref{lem:pressure}, together with explicit versions of the cluster
expansions behind \cite{Zahradnik1984,LebowitzMazel1997,Fernandez1997}, would
give explicit values of $\beta_0(d,y)$.

% ============================================================
\section*{Acknowledgment of AI Assistance}
The author acknowledges the substantial assistance of ChatGPT (OpenAI) in
exploring ideas and proof strategies, checking calculations and preparing the
manuscript, and the assistance of Claude (Anthropic), accessed through
claude.ai, in the critical review of the manuscript and of the proofs,
including computer checks of the finite combinatorial statements, and in
checking the literature. The author reviewed all AI-assisted contributions and
takes full responsibility for the content of the article.

\end{document}